\documentclass[runningheads]{llncs}

\usepackage[T1]{fontenc}
\usepackage{booktabs,colortbl}
\usepackage{graphicx}
\usepackage{wrapfig}
\usepackage{tikz}
\usepackage{url}
\usepackage{tcolorbox}
\tcbuselibrary{skins}
\usepackage{amsmath} 
\usepackage{pifont}
\usepackage{threeparttable}

\usepackage{multirow}

\definecolor{transactionmetric}{HTML}{81649F}
\definecolor{rewardmetric}{HTML}{B76B2B}
\newcommand{\metricbadge}[1]{%
  \tikz[baseline=(metric.base)]{%
    \ifnum#1<4\def\metricfill{transactionmetric}%
    \else\def\metricfill{rewardmetric}\fi
    \node[circle,fill=\metricfill,draw=none,
      inner sep=0pt,minimum size=10pt,text=white,
      font=\sffamily\bfseries\fontsize{7}{7}\selectfont]
      (metric) {#1};%
  }%
}
\newcommand{\metricheading}[2]{%
  \noindent\metricbadge{#1}\hspace{3.5pt}%
  \textbf{{#2}}\space\ignorespaces
}

\newcommand{\compactdisplayspacing}{%
  \setlength{\abovedisplayskip}{4pt plus 1pt minus 1pt}%
  \setlength{\belowdisplayskip}{4pt plus 1pt minus 1pt}%
  \setlength{\abovedisplayshortskip}{2pt plus 1pt minus 1pt}%
  \setlength{\belowdisplayshortskip}{2pt plus 1pt minus 1pt}%
}
\AddToHook{cmd/normalsize/after}{\compactdisplayspacing}
\AddToHook{cmd/small/after}{\compactdisplayspacing}
\AtBeginDocument{\compactdisplayspacing}

\AddToHook{env/figure/begin}{%
  \setlength{\abovecaptionskip}{4pt}%
  \setlength{\belowcaptionskip}{0pt}%
}
\AddToHook{env/table/begin}{\setlength{\belowcaptionskip}{5pt}}
\newtcolorbox{summaryhead}{%
  enhanced,
  frame hidden,
  interior hidden,
  borderline west={0.8pt}{0pt}{rewardmetric},
  boxrule=0pt,
  sharp corners,
  boxsep=0pt,
  left=7pt,right=0pt,
  top=2pt,bottom=2pt,
  before skip=6pt,after skip=5pt,
  fontupper=\normalfont\normalsize\itshape,
  coltext=black,
}

\newtcolorbox{leakagecriterionbox}{%
  enhanced,
  frame hidden,
  interior hidden,
  borderline={0.45pt}{0pt}{black,dash pattern=on 2pt off 2pt},
  sharp corners,
  boxrule=0pt,
  boxsep=0pt,
  left=5pt,right=5pt,
  top=4pt,bottom=4pt,
  before skip=0pt,after skip=0pt,
  fontupper=\normalfont\footnotesize\compactdisplayspacing,
  coltext=black,
}
\newenvironment{leakagecriterion}{%
  \par\addvspace{5pt}\noindent\hfill
  \begin{minipage}{0.85\linewidth}
  \begin{leakagecriterionbox}
}{%
  \end{leakagecriterionbox}
  \end{minipage}\hfill\null\par\addvspace{5pt}
}

\newenvironment{packeditemize}{
	\begin{list}{$\bullet$}{
		\setlength{\labelwidth}{4pt}
		\setlength{\itemsep}{0pt}
		\setlength{\leftmargin}{12pt}
		\addtolength{\leftmargin}{\labelsep}
		\setlength{\parindent}{0pt}
		\setlength{\listparindent}{\parindent}
		\setlength{\parsep}{0pt}
		\setlength{\topsep}{2pt}}}{\end{list}}

\begin{document}

\title{The \textit{Tell} in the Ring: Rethinking Monero’s \\Ring Privacy via Mining Rewards} 



\titlerunning{Rethinking Monero’s Ring Privacy via Mining Rewards}





\author{
Qishuang Fu\inst{1}\and
Hang Zheng\inst{1} \and
Yuexin Xiang\inst{1,2} \and
Ying-Teng Chen\inst{1} \and
Joseph K.~Liu\inst{1} \and
Shirui Pan\inst{3} \and
Qin Wang\inst{4} \and
Weiqing Wang\inst{1} \and
Tsz Hon Yuen\inst{1}
}

\authorrunning{Q. Fu et al.}

\institute{
Monash University, Australia\\
\email{qishuang.fu@monash.edu, hzhe0079@student.monash.edu}\\
\email{\{yuexin.xiang,ying-teng.chen,joseph.liu\}@monash.edu}\\
\email{\{teresa.wang,john.tszhonyuen\}@monash.edu}
\and
Digital Finance CRC, Australia
\and
Griffith University, Australia\\
\email{s.pan@griffith.edu.au}
\and
CSIRO, Australia\\
\email{qinwangtech@gmail.com}
}

\maketitle              
\begin{abstract}


Monero hides the true spend of each input among ring members (16 by default). Yet mining rewards expose extra public information: (i) \textit{Coinbase reward amounts} are public, and (ii)  \textit{P2Pool payout records} reveal the recipient addresses of reward outputs. 
We empirically track those reward outputs in regular transaction rings using Monero main-chain data and public P2Pool records from Aug. 2022 to Jun. 2026, covering 36.9M transactions and 78.2M input rings. Surprisingly, P2Pool outputs account for only 4.65\% of ring members but appear in 55.92\% of regular transactions. 
We further identify two privacy leakages from this public reward metadata.
First, public reward amounts deterministically exclude 730,753 candidates across 608,458 single-input transactions, shrinking four 16-member rings to eight candidates each (half!). Second, public payout addresses reveal cross-ring linkage: in 52.09\% of eligible multi-input transactions, same-address candidates exactly match that address’s latest mature reward batch, compared with 1.89\% expected under random selection.
Our results show that mining rewards leave a persistent \textit{tell} in Monero rings, greatly weakening claimed ring privacy.

\keywords{Monero \and Transaction privacy \and Mining rewards}
\end{abstract}

\section{Introduction}
\label{sec-intro}



Monero protects transaction privacy by hiding which ring member is actually spent, what amount is transferred, and who receives it~\cite{saberhagen2013cryptonote}. A regular transaction spends one or more existing outputs. For each input, the sender forms a ring of 16 historical outputs, including one true spend and 15 decoys. A ring signature hides which ring member is actually spent. Meanwhile, RingCT hides the transferred amount, and one-time output keys conceal the recipient address~\cite{yuen2020ringct,sun2017ringct}. Observers therefore see the 16 candidates but cannot tell which one is the true spend.

However, not all ring members carry the same public information. Reward outputs created by coinbase transactions have publicly visible amounts~\cite{zero2020monero}. For P2Pool\footnote{P2Pool is a decentralized Monero mining pool that distributes block rewards directly to participating miners through coinbase outputs. In our dataset, it accounts for only 6.49\% of coinbase transactions but produces 83.83\% of all coinbase reward outputs.}, public payout records further associate these outputs with their recipient addresses~\cite{hammad2024monero}. When such reward outputs later appear in regular transaction rings, this public information can distinguish or associate candidates that would otherwise remain hidden within the ring.


\begin{table}[htbp]
\centering
\begin{threeparttable}
\caption{Empirical studies on Monero transaction privacy.}
\label{tab:empirical-comparison}
\vspace{-0.1in}
\fontsize{9}{11}\selectfont
\setlength{\tabcolsep}{3pt}
\renewcommand{\arraystretch}{1.05}
\begin{tabular}{@{}c@{}}
\resizebox{\linewidth}{!}{%
\begin{tabular}{@{}rlccr@{}}
\toprule
\multicolumn{1}{c}{\textbf{Study}} & \multicolumn{1}{c}{\textbf{Measurement}} & \multicolumn{1}{c}{\textbf{Period}} & \multicolumn{1}{c}{\textbf{Privacy threat}} & \multicolumn{1}{c}{\textbf{Metric}}\\
\midrule
Kumar~\cite{kumar2017traceability}
& Input structure, mixin ages, and traceability & \cellcolor{orange!15}2014--17 & Spend tracing & Traced inputs (\%)\\
M{\"o}ser~\cite{moser2018empirical}
& Ring-member ages, pool activity, and tracing & \cellcolor{orange!15}2014--17 & Spend inference & Trace/guess (\%)\\
Yu~\cite{yu2019new}
& Closed-set tracing across CryptoNote chains & \cellcolor{orange!15}2014--18 & Spend tracing & Tracing gain\\
Hinteregger~\cite{hinteregger2019crosschain}
& Fork intersections and residual ring anonymity & \cellcolor{orange!15}2014--18 & Set reduction & Effective ring size\\
Wijaya~\cite{wijaya2021transparency}
& Pool payout linkage and spent-output ages & \cellcolor{orange!15}To Nov 2019 & Spend tracing & Traced inputs (\%)\\
Chervinski~\cite{chervinski2021flooding}
& Output supply and simulated flooding traceability & \cellcolor{orange!15} Aug 2020\tnote{$\dagger$} &  Flooding/tracing & Traced inputs (\%)\\
ACK-J~\cite{ackj2022lord}
& Transaction features and true-spend prediction & \cellcolor{orange!15}2022\tnote{*} & Spend prediction & F1\\
Vijaya.~\cite{vijayakumaran2023analysis}
& Ring-graph decomposition and joint traceability & \cellcolor{orange!15}To Jan 2022 & Spend tracing & Traced rings (\%)\\
Hammad~\cite{hammad2024monero}
& Wallet bugs, coinbase heuristics, P2Pool merging & \cellcolor{orange!15}2014--23\tnote{*} & Tracing/pruning & Precision/size\\
Rucknium~\cite{rucknium2024flooding}
&  Suspected flood volume and ring-size estimates & \cellcolor{orange!15} Mar 2024\tnote{$\ddagger$} & Set reduction &  Est. effective size\\
Yang~\cite{yang2025deanonymizing}
& Age-weighted matching and spend prediction & \cellcolor{orange!15}2015--17; 22\tnote{*} & Spend prediction & F1\\
Kopyciok~\cite{kopyciok2026monero}
& DEX adoption, swap patterns, and trade linkage & \cellcolor{orange!15}2025 (2 wk) & Trade linkage & Candidates/trade\\
\midrule
\multicolumn{1}{c}{\textbf{Our work}}
& Reward supply, ring exposure, and batch linkage & \cellcolor{orange!15} 2022--26 & Excl./linkage & Excl./match (\%)\\
\bottomrule
\end{tabular}%
}%
\end{tabular}
\begin{tablenotes}[flushleft]
\scriptsize
\item[-] \textit{excl.} means candidate exclusion; \textit{set reduction/pruning}  and \textit{size} concern ring anonymity sets; 
\item[$\dagger$] Aug. 2020 mainnet data, private-testnet checks, and 1--12-month flooding simulations.
\item[$\ddagger$] Mar. 2024 incident; ring-size estimates assume adversarial flooding;
* Includes test/stagenet data.
\end{tablenotes}
\end{threeparttable}
\end{table}

Early studies~\cite{kumar2017traceability,moser2018empirical} revealed traceability in Monero transactions by exploiting historical spending relationships and differences in ring-member ages.
Wijaya et al.~\cite{wijaya2021transparency} subsequently analyzed miner-related transactions using block and payout records published by mining pools.
Hammad and Victor~\cite{hammad2024monero} further applied the output-merging heuristic to P2Pool reward outputs, using public payout-address information to identify potential reward consolidation transactions.
Flooding studies additionally examine how attacker-controlled outputs can weaken ring anonymity~\cite{chervinski2021flooding,rucknium2024flooding}.
These studies demonstrate that public mining-pool records provide additional clues for inferring spending relationships.

However, a key gap remains. Prior work does not systematically characterize how mining reward outputs enter Monero rings and affect ring privacy. It remains unclear how widely these outputs appear and recur across rings, how their public amounts enable deterministic candidate exclusion, and whether public payout addresses reveal cross-ring associations beyond random chance.

We therefore ask: \textit{To what extent does public mining-reward information weaken Monero ring privacy?}


\smallskip
\noindent\textbf{Our work.} 
To quantify how public reward information affects candidate sets in Monero transactions, we collect Monero main-chain data and public P2Pool payout records covering August 2022 to June 2026.
We link reward outputs to public recipient addresses and their subsequent ring references.
Using these data, we characterize regular transactions and ring members, analyze reward-output distribution and transaction coverage, and examine candidate exclusion and cross-ring associations enabled by public amounts, addresses, and reward timing.
Our main contributions are as follows:

\begin{packeditemize}
    \item \textbf{Systematic characterization of modern Monero transactions and ring members} (\S\ref{sec-charac}).
    We characterize regular transactions and their candidate sets through transaction structure, ring-member ages, and output reuse.
    Transactions with at least three inputs account for only 7.17\% of regular transactions but contribute 41.64\% of all input rings.
    Ring members are mostly recent outputs but exhibit a long age tail, while the same outputs are repeatedly referenced across transactions over extended periods.

    \item \textbf{Linking mining reward distribution to candidate sets in regular transactions} (\S\ref{sec-rewards}).
    We link payout records, public payout addresses, and subsequent ring references to quantify reward-output supply, address reuse, and transaction coverage.
    P2Pool produces most coinbase outputs, and its outputs account for only 4.65\% of all ring members but appear in 55.92\% of regular transactions.
    These results show that outputs with public reward information are widely present in regular transaction candidate sets.

    \item \textbf{Deterministic candidate exclusion and potential consolidation identification using public reward information} (\S\ref{sec-privacy}).
    We use constraints between public coinbase amounts and transaction fees to deterministically exclude candidates in 608,458 single-input transactions.
    For multi-input transactions, we assess potential consolidation patterns using cross-ring address coverage, address-label permutations, and matching against recent rewards.
    In the eligible comparison sample, 52.09\% of transactions contain same-address candidates that exactly match the address's latest batch of mature rewards, compared with a conditional expectation of only 1.89\%, further supporting the identified cross-ring associations.
\end{packeditemize}

\section{Preliminaries}
\label{sec-preli}
We first introduce the structure and privacy mechanisms of regular Monero transactions.
We then describe the characteristics of coinbase transactions and the relationship between P2Pool payout addresses and payout outputs.

\subsection{Regular Transactions}
Monero uses an output-based transaction model. Each output represents funds that its recipient can later spend. A regular transaction consumes one or more existing outputs as inputs and creates new outputs, typically for the recipient and as change to the sender~\cite{zero2020monero}.

To hide the output actually being spent, each input references a set of historical outputs, forming an input ring.
The ring contains the true spent output and additional outputs serving as decoys, collectively called ring members.
Under the standard configuration introduced in the August 2022 upgrade, each ring contains 16 members: one true spent output and 15 decoys~\cite{monero2022upgrade}.
A ring signature proves that the sender is authorized to spend one of these outputs without revealing which one~\cite{goodell2019clsag}.
Each input corresponds to one ring, so a transaction with multiple inputs exposes multiple input rings.

\begin{figure}[t]
    \centering
    \includegraphics[width=0.85\linewidth,trim=0 13.25bp 0 10.45bp,clip]
    {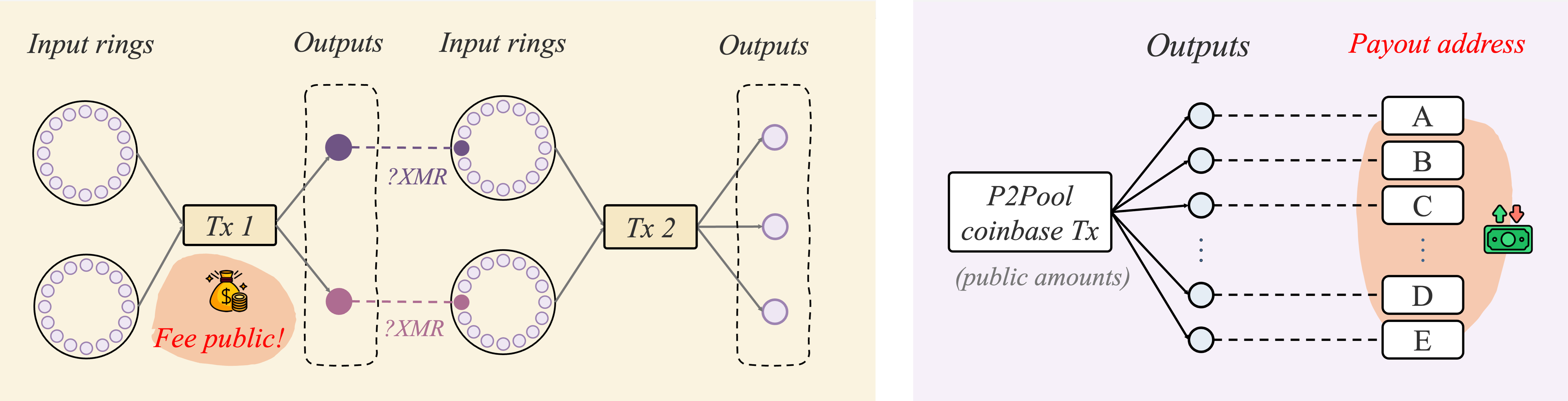}
    \caption{Structure of regular (\textit{left}) and coinbase (\textit{right}) transactions.}
    \label{fig:monero-tx-structure}
\end{figure}

A ring reference does not establish that the referenced output was spent.
The same output may therefore appear in multiple rings without being spent repeatedly. Figure~\ref{fig:monero-tx-structure}~(\textit{left}) illustrates how regular
transactions create outputs that may later appear as members
of other transactions' input rings.
Each input also includes a key image, which enables double-spend detection without revealing which ring member is spent~\cite{zero2020monero}.

The ring members form the input's nominal anonymity set.
Observable information may rule out some members as the actual spend, reducing the remaining candidate set.
Additional associations among candidates, however, do not necessarily establish which output was spent.

In addition to hiding which output is spent, Monero uses one-time output keys to conceal the association between on-chain outputs and recipient addresses.
Ring Confidential Transactions hide the amounts in regular transactions~\cite{noether2015ringct}.
Meanwhile, input and output counts, ring members, transaction fees, and the timestamp remain publicly visible~\cite{zero2020monero}.

\subsection{Coinbase Transactions}
Each Monero block contains a coinbase transaction that distributes the mining reward.
Unlike regular transactions, a coinbase transaction does not spend existing outputs and therefore does not contain ordinary input rings.
The outputs it creates are called coinbase outputs or reward outputs, and their amounts are publicly visible~\cite{zero2020monero}.
Coinbase outputs are subject to a 60-block maturity period before they can be spent~\cite{zero2020monero}.
This requirement must be accounted for when identifying the latest eligible rewards at a transaction's block height.

P2Pool sends the rewards to miners through coinbase transactions~\cite{p2pool}.
The address receiving a reward is called a \emph{payout address}, and the corresponding reward output is called a \emph{payout output}~\cite{p2pool}.
The same payout address can receive multiple payout outputs across different blocks.
Although these outputs have distinct one-time output keys, public P2Pool payout records allow them to be linked to the same recipient address~\cite{hammad2024monero}. Figure~\ref{fig:monero-tx-structure}~(\textit{right}) illustrates coinbase
outputs and their association with public payout addresses
in the P2Pool case.
These reward outputs can later be spent in regular transactions or included as decoys in their input rings.

\section{Our Measurements}
\label{sec-measurements}

To examine how public mining-reward information affects Monero ring privacy, we construct a linked dataset of Monero transactions and P2Pool payout records and develop the corresponding measurement methodology.

\subsection{Data Collection}
\label{sec-data}



We run and synchronize a Monero full node~\cite{monero_v01851} and use its local RPC interface to retrieve main-chain block and transaction records covering 13 August 2022 to 30 June 2026. We choose this starting date because it marks the network upgrade that increased the ring size from 11 to 16~\cite{monero2022upgrade}.

For both coinbase and regular transactions, we record block timestamps, input/output counts, and output public keys.
We also record regular transaction fees and public amounts of coinbase outputs.
For regular transactions, we extract the member indices of each input ring and resolve them to historical outputs, obtaining creation times and whether they originate from coinbase transactions.


We also collect historical reward records from the public P2Pool Observer websites~\cite{p2pool_observer}. These records identify P2Pool-mined blocks and list the amount and recipient address of each reward output. We match them to on-chain coinbase transactions and track each reward output in later regular transaction rings.

Our collected datasets comprise:
\begin{packeditemize}
    \setlength{\emergencystretch}{2em}
    \item \textbf{Monero mainchain:} 1,021,094 blocks, 36,919,805 regular transactions, 78,236,425 input rings, and 6,546,156 coinbase outputs.
    \item \textbf{P2Pool:} 5,487,328 payout outputs and 30,706 payout addresses.
\end{packeditemize}

\begingroup
\setlength{\intextsep}{4pt}
\setlength{\columnsep}{12pt}
\setlength{\emergencystretch}{2em}
\suppressfloats[t]
\begin{wrapfigure}{r}{0.52\linewidth}
    \centering
    \includegraphics[width=\linewidth,trim=0 2.63bp 0 8.60bp,clip]
    {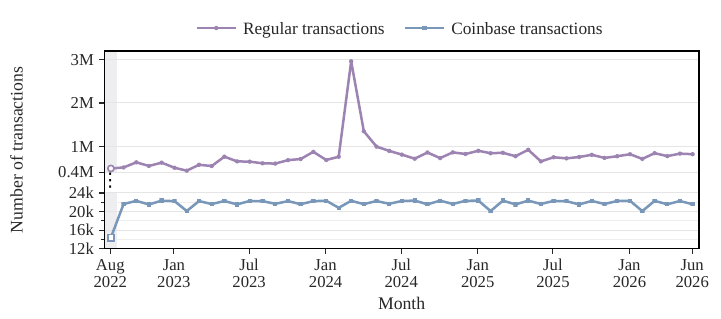}
    \par\vspace{-8pt}
    \setlength{\abovecaptionskip}{3pt}
    \setlength{\belowcaptionskip}{0pt}
    \caption{Monthly transaction counts.}
    \label{fig:data_collection_monthly}
\end{wrapfigure}

\smallskip
\noindent Figure~\ref{fig:data_collection_monthly} shows monthly counts of regular and coinbase transactions over our collection period. Coinbase transaction counts remain relatively stable, while regular transaction counts fluctuate more substantially. The sharp increase in March 2024 coincides with previously reported transaction flooding. Such flooding may introduce attacker-controlled outputs into other transactions' rings, weakening their anonymity~\cite{rucknium2024flooding}.
\par\endgroup

\subsection{Measurement Methodology}
\label{sec-methodology}

We consider a passive observer using only public Monero blockchain data and P2Pool payout records. The observer can see ring members, transaction fees, coinbase amounts, and published P2Pool payout addresses, but has no access to wallet secrets or ground-truth spends. The observer attempts to exclude impossible ring candidates and identify possible reward consolidation.

We organize our measurement around two aspects. We first characterize how outputs appear and recur across regular transaction rings. We then examine the public information exposed by mining rewards once these outputs enter the rings. Each aspect is studied along three dimensions.

\begin{packeditemize}
    \setlength{\emergencystretch}{2em}

    \item \textbf{Transaction and ring characteristics}
    (\S\ref{sec-charac}). 
    We first characterize \metricbadge{1} \emph{transaction structure}, \metricbadge{2} \emph{ring-member ages}, and \metricbadge{3} \emph{output reuse}.
    Input counts determine how many rings a transaction exposes, while member ages and output reuse show how candidates are distributed over time and reused across rings.
    These measurements establish where information attached to one output can affect one or multiple rings.

    \item \textbf{Public reward information}
    (\S\ref{sec-rewards}).
    We then measure \metricbadge{4} \emph{reward-output supply}, \metricbadge{5} \emph{payout-address reuse}, and their \metricbadge{6} \emph{exposure in regular transaction rings}.
    These analyses show how much public reward information enters the ring population and how widely it affects transaction candidate sets.
\end{packeditemize}

Finally, we examine whether public reward information reduces uncertainty about spending (\S\ref{sec-privacy}).
For single-input transactions, amount-based exclusion removes ring members that cannot cover the transaction fee.
This reduces the set of possible true inputs even when the actual spend remains unknown.

For multi-input transactions, cross-ring analysis examines whether candidates share a payout address and match its recent reward history more often than expected under random baselines.
Such patterns are consistent with consolidating rewards paid to the same address and can link candidates across otherwise separate rings.
They provide evidence of spending relationships without identifying the actual spent outputs.

\section{Characterizing Monero Transactions}
\label{sec-charac}


We characterize regular transaction rings along three dimensions: transaction structure, ring-member ages, and output reuse.



\smallskip
\metricheading{1}{Transaction structure.}
Although Monero hides transaction amounts, input and output counts
remain publicly visible and describe the basic structure of a transaction.
For example, a transaction may consume multiple existing outputs and create both a payment output and a change output.
We therefore examine the joint distribution of input and output counts to identify common transaction structures, and assess how transactions with different input counts contribute to the total number of input rings.



\begin{figure}[!]
\centering
\begin{minipage}[t]{5.44cm}
    \vspace{0pt}
    \centering
    \includegraphics[width=\linewidth,trim=0 9.41bp 0 4.84bp,clip]
    {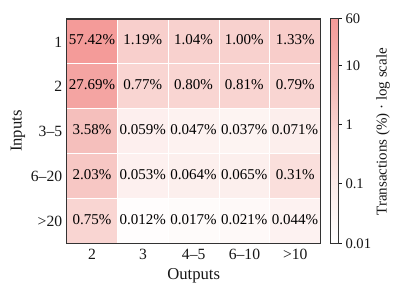}
\end{minipage}%
\hspace{0.32cm}%
\begin{minipage}[t]{4cm}
    \vspace{0pt}
    \centering
    \vspace*{-2mm}
    \includegraphics[width=\linewidth,trim=0 9.95bp 0 4.44bp,clip]
    {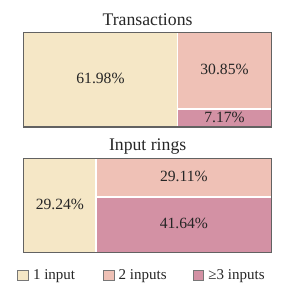}
\end{minipage}


\caption{Input--output distribution (\textit{left}) and transaction/ring shares (\textit{right}).}
\label{fig:transaction_structure}
\end{figure}

Figure~\ref{fig:transaction_structure}~(\textit{left}) shows the joint distribution of input and output counts in regular transactions. 
Two-output transactions dominate, accounting for 91.47\% of the total.
Transactions with one input and two outputs account for 57.42\% of the total, while those with two inputs and two outputs account for 27.69\%. 

Figure~\ref{fig:transaction_structure}~(\textit{right}) groups regular transactions by whether they contain one, two, or at least three inputs. 
For each group, it shows the percentage of all transactions and
the percentage of all input rings contained in those transactions.
Transactions with three or more inputs account for only 7.17\% of the transactions but contribute 41.64\% of all input rings. 

Overall, most regular transactions have one or two inputs and two outputs, while the less common transactions with three or more inputs contribute disproportionately to the total number of input rings.

\smallskip
\metricheading{2}{Ring-member age distribution.}
The input rings of regular transactions reference outputs created at different times.
Ring-member age is the time between an output's creation and its reference in a ring.
To understand whether these members mainly come from recent or older outputs, and how members of different ages are distributed within a ring, we examine ages both across all member references and within individual rings.

\begin{figure}[t]
    \centering
    \begin{minipage}[t]{4.72cm}
        \centering
        \includegraphics[width=\linewidth,trim=0 7.40bp 0 6.65bp,clip]
    {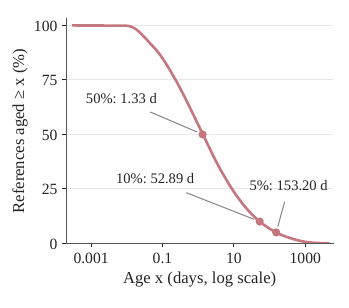}
    \end{minipage}%
    \hspace{0.32cm}%
    \begin{minipage}[t]{4.72cm}
        \centering
        \includegraphics[width=\linewidth,trim=0 7.29bp 0 6.65bp,clip]
    {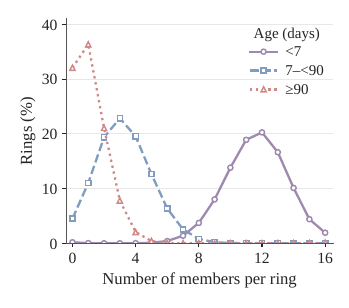}
    \end{minipage}

    \caption{Ring-member ages across all rings (\textit{left}) and within rings (\textit{right}).}
    \label{fig:ring_member_age}
\end{figure}

Figure~\ref{fig:ring_member_age}~(\textit{left}) shows the age distribution of ring members, with the curve indicating the percentage of members whose ages meet or exceed each threshold.
Approximately half of ring members are no more than 1.33 days old when referenced, and 75\% are no more than 8.79 days old, indicating that recently created outputs occupy most candidate positions.
Meanwhile, approximately 10\% of members are more than 52.89 days old when referenced, and 5\% are more than 153.20 days old.
Thus, most ring members involve recent outputs, while outputs created several months earlier also appear in the rings of transactions.


Figure~\ref{fig:ring_member_age}~(\textit{right}) shows ring composition across three age groups: $<7$ days, 7--$<90$ days, and $\geq90$ days. In 69.65\% of rings, 10--13 members are younger than 7 days, while the most common count for members aged 7--$<90$ days is three. In contrast, 89.51\% of rings contain at most two members aged 90 days or older, and 32.07\% contain none. Thus, recent outputs dominate most rings, while older members are typically sparse.

\smallskip
\metricheading{3}{Output reuse across rings.}
The same historical output can appear in multiple input rings, causing different rings to share members.
Information of an output may therefore be used to analyze multiple rings rather than just one.
To examine how common this sharing is, we count the distinct input rings that reference each output and distinguish references within a single transaction from those across multiple transactions.
We also measure the time between the first and last observed references to determine whether reuse is concentrated within a short period or spread over a longer interval.

\begin{figure}[!]
\centering
\begin{minipage}[t]{4.72cm}
    \centering
    \includegraphics[width=\linewidth,trim=0 7.29bp 0 6.65bp,clip]
    {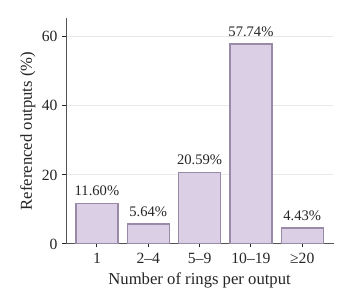}
\end{minipage}%
\hspace{0.32cm}%
\begin{minipage}[t]{4.72cm}
    \centering
    \includegraphics[width=\linewidth,trim=0 7.29bp 0 6.65bp,clip]
    {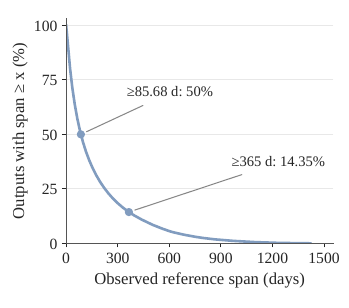}
\end{minipage}
\caption{Output reuse: reference counts (\textit{left}) and reference spans (\textit{right}).}
\label{fig:output_reuse}
\end{figure}

Figure~\ref{fig:output_reuse}~(\textit{left}) shows the distribution of the number of rings referencing each output.
Only 11.60\% of outputs appear in a single ring, whereas 57.74\% appear in 10--19 rings.
Overall, 62.17\% appear in at least ten rings.
The mean number of rings referencing an output is 10.66, and the median is 11, indicating that repeated references are common among the referenced outputs rather than limited to a few heavily referenced ones.
This reuse also extends across transactions: 88.40\% of outputs are referenced by multiple distinct transactions.
Additionally, 0.894\% of regular transactions contain an output that appears in more than one of their input rings.
Thus, the same historical output commonly serves as a candidate member in multiple transactions, creating overlap between their rings.

Figure~\ref{fig:output_reuse}~(\textit{right}) further shows the temporal distribution of this reuse.
The curve indicates the percentage of outputs whose time between the first and last observed references reaches or exceeds each threshold.
Among outputs referenced by at least two distinct transactions, the median span is 85.68 days.
The span is at least 30 days for 75.13\% of these outputs, at least 90 days for 48.70\%, and at least one year for 14.35\%.
Repeated references to the same output are therefore not confined to short periods but often span several months or longer.
Output reuse thus creates shared candidate members across transactions and extends this sharing over time.

\begin{summaryhead}
\textbf{Finding 1.}
Transactions with many inputs contribute disproportionately to the ring population~\mbox{(\metricbadge{1})}.
Most ring members are recent outputs, with a long tail of older candidates~\mbox{(\metricbadge{2})}.
Repeated references to the same outputs connect rings across transactions over periods of several months or longer~\mbox{(\metricbadge{3})}.
\end{summaryhead}


\section{Analyzing Mining Rewards}
\label{sec-rewards}




We next analyze mining rewards through reward-output supply, payout-address reuse, and their exposure in regular transaction rings.


\smallskip
\metricheading{4}{Reward output supply.}
Each Monero block contains one coinbase transaction that distributes the mining reward, but the number of reward outputs varies across blocks.
A coinbase transaction may create a single output or split the reward among multiple outputs.
The number of blocks therefore does not directly indicate how many reward outputs are created.
To identify the main sources of reward outputs, we group coinbase transactions by output count and reward source and compare their shares and mean outputs per transaction.
We also examine how reward splitting changes over time.

\begin{table}[!htbp]
\caption{Coinbase reward output supply.}
\label{tab:coinbase_reward_supply}
\centering
\small

\definecolor{tableshare}{HTML}{D391A4}
\definecolor{tablesharerest}{HTML}{E1E4E8}

\newcommand{\sharewithpie}[1]{%
  #1\hspace{3pt}%
  \tikz[baseline=-0.55ex]{%
    \fill[tablesharerest] (0,0) circle[radius=4pt];
    \ifdim#1pt=100pt
      \fill[tableshare] (0,0) circle[radius=4pt];
    \else
      \fill[tableshare] (0,0) -- (90:4pt)
        arc[start angle=90,end angle={90-3.6*#1},radius=4pt]
        -- cycle;
    \fi
  }%
}

\setlength{\tabcolsep}{3pt}
\arrayrulecolor{black}

\resizebox{0.9\linewidth}{!}{%
\begin{tabular}{lcrrrrc}
\toprule

&
\raisebox{-2ex}[0pt][0pt]{\textbf{Category}}
& \multicolumn{2}{c}{\textbf{Coinbase Txs}}
& \multicolumn{2}{c}{\textbf{Reward outputs}}
& \raisebox{-2ex}[0pt][0pt]{%
    \begin{tabular}[c]{@{}c@{}}
      \textbf{Mean outputs}\\
      \textbf{per Tx}
    \end{tabular}} \\

\cmidrule(lr){3-4}\cmidrule(lr){5-6}
& & \multicolumn{1}{c}{count}
  & \multicolumn{1}{c}{share (\%)}
  & \multicolumn{1}{c}{count}
  & \multicolumn{1}{c}{share (\%)}
  & \\

\cmidrule(lr){1-4}\cmidrule(lr){5-7}

\multirow{2}{*}{by output}
& single-output & 951,345 & \sharewithpie{93.17}
& 951,345 & \sharewithpie{14.53} & 1.00 \\

& multi-output & 69,749 & \sharewithpie{6.83}
& 5,594,811 & \sharewithpie{85.47} & 80.21 \\

\cmidrule(lr){1-4}\cmidrule(lr){5-7}

\multirow{2}{*}{by reward}
& P2Pool & 66,286 & \sharewithpie{6.49}
& 5,487,328 & \sharewithpie{83.83} & 82.78 \\

& other & 954,808 & \sharewithpie{93.51}
& 1,058,828 & \sharewithpie{16.17} & 1.11 \\

\cmidrule(lr){1-4}\cmidrule(lr){5-7}

& \textbf{all coinbase}
& 1,021,094 & \sharewithpie{100.00}
& 6,546,156 & \sharewithpie{100.00} & 6.41 \\

\bottomrule[0.9pt]
\end{tabular}%
}

\end{table}

Table~\ref{tab:coinbase_reward_supply} compares coinbase output supply using two classifications: single-output versus multi-output transactions, and P2Pool versus other reward sources.
Multi-output transactions account for only 6.83\% of coinbase transactions but produce 85.47\% of coinbase outputs.
By reward source, P2Pool accounts for only 6.49\% of coinbase transactions yet produces 83.83\% of all coinbase outputs.
Its transactions create an average of 82.78 outputs, compared with only 1.11 for the remaining coinbase transactions.
Thus, most coinbase outputs are produced by the relatively small number of multi-output transactions.
By distributing block rewards to multiple payout addresses, P2Pool contributes a much larger share of coinbase outputs than its share of blocks.

\begin{figure}[t]
    \centering
    \includegraphics[width=0.8\linewidth,trim=0 13.25bp 0 10.45bp,clip]
    {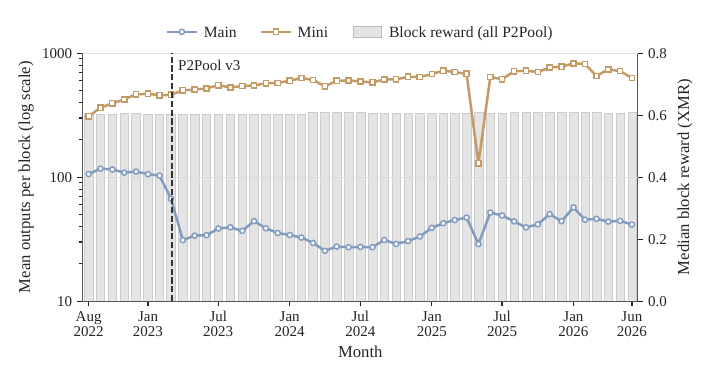}
    \caption{Monthly P2Pool outputs per block (mean) and block rewards (median).}
    \label{fig:p2pool_reward_splitting}
\end{figure}

Given P2Pool's dominant contribution to coinbase outputs, we compare reward splitting in P2Pool Main and Mini over time.
Figure~\ref{fig:p2pool_reward_splitting} shows their monthly mean outputs per block, alongside the median block reward across all P2Pool blocks.
Main's marked decline around March 2023 coincides with the v3 upgrade~\cite{p2pool2023v3}, whose rules shortened its reward window and reduced the number of addresses receiving rewards and the corresponding outputs.
Mini had a lower hashrate at the time and was less likely to reach the cumulative-work limit, so it was less affected. Additionally, both Main and Mini exhibit another temporary decline in May 2025, possibly reflecting hashrate changes and more concentrated reward distribution.
During this period, a high-hashrate miner was reported to have joined P2Pool, making it harder for other miners to find valid shares.
This may have reduced the number of addresses eligible for rewards and, consequently, the number of outputs created per block.

\begin{summaryhead}
\textbf{Finding 2.}
Most coinbase outputs are produced by a small fraction of multi-output transactions, primarily from P2Pool.
Even when block rewards remain largely unchanged, changes in reward distribution rules and hashrate can substantially alter the number of reward outputs created in each new block~\mbox{(\metricbadge{4})}.
\end{summaryhead}

\smallskip
\metricheading{5}{Payout address reuse and reward concentration.}
P2Pool's public payout records list the amount and recipient address of each reward output.
These records allow us to link outputs received by the same address across different blocks.
To examine address reuse and reward concentration, we analyze the distribution of output counts per address and compare output shares with reward-amount shares across address groups.

\begin{figure}[!]
\centering
\begin{minipage}[t]{4.72cm}
    \centering
    \includegraphics[width=\linewidth,trim=0 8.30bp 0 6.65bp,clip]
    {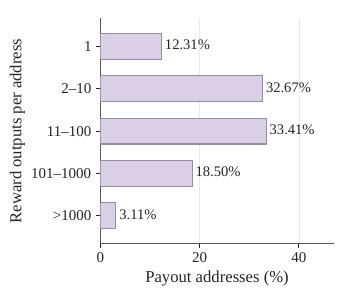}
\end{minipage}%
\hspace{0.32cm}%
\begin{minipage}[t]{4.72cm}
    \centering
    \includegraphics[width=\linewidth,trim=0 8.22bp 0 20.82bp,clip]
    {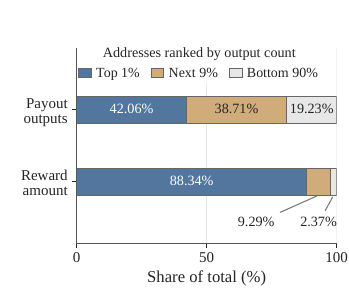}
\end{minipage}
\caption{P2Pool outputs per address (\textit{left}) and output/reward shares (\textit{right}).}
\label{fig:payout_address_reuse}
\end{figure}

Figure~\ref{fig:payout_address_reuse}~(\textit{left}) shows the number of reward outputs received by each address.
Only 12.31\% of addresses received a single output, while the remaining addresses received rewards more than once.
Addresses receiving 2--10 and 11--100 outputs account for 32.67\% and 33.41\% of all addresses, respectively.
Although only 3.11\% of addresses received more than 1,000 outputs, further aggregation shows that they account for 60.57\% of the attributed reward outputs.
Thus, address reuse is both widespread and concentrated: a small set of repeatedly used public addresses links most reward outputs across blocks.

Figure~\ref{fig:payout_address_reuse}~(\textit{right}) compares output shares and reward-amount shares for the same address groups.
We rank addresses by output count and divide them into the top 1\%, the next 9\%, and the bottom 90\%, keeping these groups fixed for both measures.
The top 1\% of addresses received 42.06\% of outputs but 88.34\% of the total reward amount.
The bottom 90\% received 19.23\% of outputs but only 2.37\% of the reward amount.
The top-ranked address group therefore not only accumulated many outputs but also received outputs with higher average amounts.
Consequently, reward amounts are more concentrated among a small number of public addresses than output counts.

\smallskip
\metricheading{6}{Presence in regular transaction rings.}
P2Pool creates many reward outputs by splitting block rewards, but whether these outputs also appear widely in regular transaction rings requires further examination.
We therefore match P2Pool payout records with on-chain ring-member records to track references to these outputs in subsequent transactions.
We first measure their share of all ring members and the proportions of rings and transactions containing at least one such member.
We then examine the number of P2Pool members per ring to determine whether they typically occupy only a few candidate positions or appear in larger numbers within the same ring.

\begin{figure}[!]
\centering
\begin{minipage}[t]{4.72cm}
    \centering
    \includegraphics[width=\linewidth,trim=0 7.52bp 0 8.61bp,clip]
    {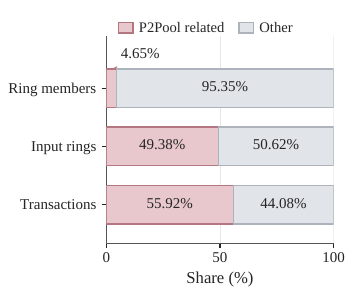}
\end{minipage}%
\hspace{0.32cm}%
\begin{minipage}[t]{4.72cm}
    \centering
    \includegraphics[width=\linewidth,trim=0 7.50bp 0 15.15bp,clip]
    {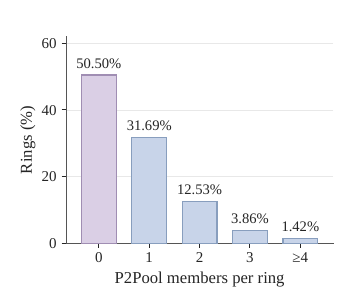}
\end{minipage}
\caption{P2Pool ring exposure (\textit{left}) and within-ring composition (\textit{right}).}
\label{fig:p2pool_ring_exposure}
\end{figure}

99.98\% of the P2Pool reward outputs had been referenced by at least one regular transaction ring.
Figure~\ref{fig:p2pool_ring_exposure}~(\textit{left}) shows their presence at the ring-member, input-ring, and transaction levels.
P2Pool outputs account for only 4.65\% of all ring members, yet 49.38\% of input rings and 55.92\% of regular transactions contain at least one P2Pool member.
Thus, although these outputs represent a small share of all candidate members, they appear in nearly half of input rings and more than half of regular transactions.

Figure~\ref{fig:p2pool_ring_exposure}~(\textit{right}) further shows the number of P2Pool members within individual rings.
Among fully resolved 16-member rings, 31.69\% contain one P2Pool member and 12.53\% contain two, while relatively few contain three or more.
Among rings containing at least one P2Pool member, 89.33\% contain only one or two.
Together, the Figure~\ref{fig:p2pool_ring_exposure} shows that P2Pool outputs appear widely across regular transactions but typically occupy only one or two candidate positions in the rings that contain them.

\begin{summaryhead}
\textbf{Finding 3.}
Reused P2Pool payout addresses link reward outputs across blocks, with amounts more concentrated among a small set of addresses than output counts~\mbox{(\metricbadge{5})}.
P2Pool outputs reach many regular transactions but typically occupy only one or two candidate positions in rings that contain them~\mbox{(\metricbadge{6})}.
\end{summaryhead}

\section{Privacy Implications of Mining Rewards}
\label{sec-privacy}


This section examines two privacy leakages arising from public mining reward information:
\begin{packeditemize}
    \item \textbf{Amount-based candidate exclusion}~\mbox{(\metricbadge{4}, \metricbadge{6})}.
    Reward outputs expose public amounts and appear in regular transaction rings.
    We combine these amounts with transaction fees to deterministically exclude impossible candidates in single-input transactions, reducing the set of possible true inputs.
    \item \textbf{Cross-ring reward linkage}~\mbox{(\metricbadge{5}, \metricbadge{6})}.
    Reused P2Pool payout addresses associate distinct reward outputs with the same recipient.
    We combine these address associations with reward timing to identify potential consolidation patterns across the rings of multi-input transactions.
\end{packeditemize}

\begin{figure}[!]
\centering
\begin{minipage}[b]{3.68cm}
    \centering
    \includegraphics[width=\linewidth,trim=0 11.41bp 0 9.84bp,clip]
    {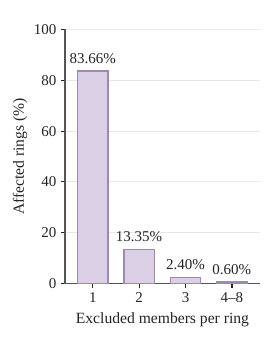}
\end{minipage}%
\hspace{0.32cm}%
\begin{minipage}[b]{5.6cm}
    \centering
    \includegraphics[width=\linewidth,trim=0 8.93bp 0 2.71bp,clip]
    {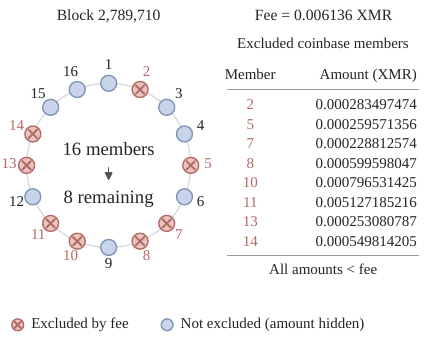}
\end{minipage}
\caption{Candidate exclusions (\textit{left}) and an eight-exclusion example (\textit{right}).}
\label{fig:amount_based_exclusion}
\end{figure}

\subsection{Amount-Based Candidate Exclusion}
\noindent\textbf{Privacy leakage.} Public coinbase amounts can reveal that some ring members are impossible spends.
This leakage reduces the set of possible true inputs even though the actual spent output remains hidden among the surviving candidates.
The exclusion follows from transaction validity: in a single-input transaction, the sole spent output must fund the new outputs and the publicly visible fee~\cite{zero2020monero}.
This constraint does not apply to individual candidates in multi-input transactions, since multiple inputs can jointly cover the fee.

Let $f(T)$ denote the fee of transaction $T$ and $v(o)$ the public amount of a coinbase ring member $o$.
Rule~1 excludes members whose amounts are below the fee; if $k$ of the ring's $n$ members are excluded, $n-k$ candidates remain.

\begin{leakagecriterion}
\textit{Rule 1. Amount-based candidate exclusion.} For a single-input transaction $T$, exclude each coinbase ring member $o$ satisfying
$ v(o) < f(T).$
\end{leakagecriterion}

We count exclusions at the output--ring level and affected transactions separately: excluding the same output in different rings contributes multiple exclusions.
Among affected 16-member rings, we measure the distribution of excluded-member counts and the number of remaining candidates.
We also measure P2Pool's share of all exclusions and count distinct outputs excluded in multiple transactions, together with their contribution to the exclusion total.

\smallskip
\noindent\textbf{Measurement results.} Applying Rule~1, we identify 730,753 candidate exclusions across 608,458 transactions.
A ring may contain multiple coinbase members whose amounts are below the fee, so the number of exclusions exceeds the number of affected transactions.
P2Pool reward outputs account for 97.02\% of all exclusions.
Figure~\ref{fig:amount_based_exclusion}~(\textit{left}) shows the distribution of excluded-member counts among the 608,342 affected 16-member rings.
Most affected rings lose only a few candidates: 83.66\% lose one and 13.35\% lose two, while exclusions of three or more members are less common.
Four transactions reach the maximum observed reduction: eight members excluded from each 16-member ring, cutting the candidate set in half.
Figure~\ref{fig:amount_based_exclusion}~(\textit{right})
shows one case.
The affected 16-member rings therefore retain between eight and fifteen candidates after this exclusion.

Furthermore, 100,018 coinbase outputs were excluded in multiple transactions, collectively accounting for 30.30\% of all exclusions.
This shows that when the same output is repeatedly referenced by different rings, its public amount can also be used repeatedly to exclude candidates across multiple transactions.

These results quantify a deterministic reduction in true-input candidates from public amount information.
Outputs that satisfy the fee constraint remain possible inputs; satisfying it does not establish that they were actually spent.

\subsection{P2Pool Reward Consolidation Patterns}


\smallskip
\noindent\textbf{Privacy leakage.} P2Pool miners can accumulate reward outputs across blocks.
When a miner spends multiple rewards in a single transaction, these reward outputs appear in different input rings.

\begin{figure}[!]
\centering
\includegraphics[width=0.8\linewidth,trim=0 9.50bp 0 2.04bp,clip]
    {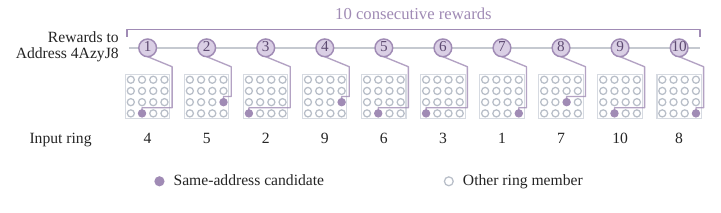}
\caption{Ten consecutive P2Pool rewards across one transaction's input rings.}
\label{fig:p2pool_consolidation_example}
\end{figure}

Figure~\ref{fig:p2pool_consolidation_example} illustrates a real example: each of the transaction's ten rings contains a different reward output associated with the same payout address.
Public payout records therefore link these otherwise separate candidates across rings.
If these candidates were spent together, the transaction would be linked to a public reward recipient; the coverage conditions below identify patterns consistent with this possibility, rather than confirm the true inputs.

To measure this pattern, let $n(T)$ denote the number of input rings in transaction $T$ and $k(a,T)$ the number containing at least one reward output associated with payout address $a$.
The address's ring coverage is $C(a,T)=k(a,T)/n(T)$.
Rule~2 uses this coverage to select transactions for the cross-ring analysis.

\begin{leakagecriterion}
\textit{Rule 2. Same-address cross-ring linkage.}
For transactions with at least ten inputs, apply each coverage filter separately:
\begin{packeditemize}
    \item \textit{At least 90\% coverage:}
    Some address $a$ satisfies $C(a,T)\geq 0.9$.
    \item \textit{Full coverage:}
    Some address $a$ satisfies $C(a,T)=1$.
    \item \textit{One-per-ring full coverage:}
    Some address $a$ has exactly one associated reward candidate in every ring.
\end{packeditemize}
\end{leakagecriterion}

For each coverage filter, we count qualifying transactions and report their proportion within each input-count group, using transactions with at least one known P2Pool candidate as the denominator.
To assess chance associations, we keep ring members fixed and perform 1,000 permutations of payout-address labels among outputs with similar P2Pool network membership, creation times, amounts, and historical reference frequencies.

For one-per-ring full-coverage transactions with distinct reward outputs and standard 16-member rings, we also test whether the candidates exactly match the address's latest $n(T)$ mature rewards available before the transaction.
We compare this full-batch matching rate with a random-selection baseline conditioned on P2Pool network and output age, excluding transactions with no alternative candidate combinations.
For matching batches, we measure the time between the earliest and latest reward creation.

\begin{figure}[!]
\centering
\begin{minipage}[b]{5.36cm}
    \centering
    \includegraphics[width=\linewidth,trim=0 9.90bp 0 10.33bp,clip]
    {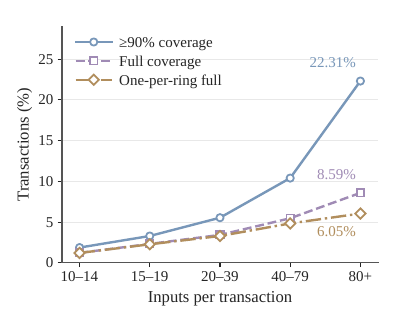}
\end{minipage}%
\hspace{0.32cm}%
\begin{minipage}[b]{4.08cm}
    \centering
    \includegraphics[width=\linewidth,trim=0 12.80bp 0 10.33bp,clip]
    {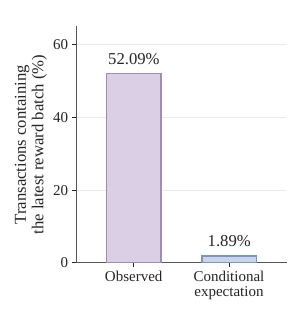}
\end{minipage}
\caption{P2Pool same-address coverage (\textit{left}) and latest reward batch matching (\textit{right}).}
\label{fig:p2pool_consolidation_statistics}
\end{figure}

\smallskip
\noindent\textbf{Measurement results.} Figure~\ref{fig:p2pool_consolidation_statistics}~(\textit{left}) shows the proportions of transactions satisfying the three coverage conditions across input-count groups.
These proportions increase with the number of inputs.
The proportion with full same-address coverage rises from 1.22\% in the 10--14 input group to 8.59\% in the group with at least 80 inputs.
When each ring is further required to contain exactly one same-address reward candidate, the proportion still rises from 1.21\% to 6.05\%.
Overall, 42,087 transactions achieve at least 90\% coverage, and 22,159 achieve full coverage.
Among the one-per-ring full-coverage transactions, 19,567 also have distinct reward outputs across rings.

None of the three high-coverage patterns appears in 1,000 random permutations. This makes the observed associations unlikely under the randomized baseline and consistent with a transaction consolidating multiple P2Pool rewards paid to the same address.

Figure~\ref{fig:p2pool_consolidation_statistics}~(\textit{right}) shows that 7,222 of the 13,865 transactions eligible for the conditional comparison (52.09\%) match the latest reward batch in full, compared with an expected 1.89\% under the conditional random-selection baseline.
Across all transactions exhibiting this pattern, the median reward creation span is approximately 11.75 days, and 90\% of these spans do not exceed 52.23 days.
These results show that rewards received by the same address over time often appear together across the rings of a single transaction, consistent with miners consolidating accumulated rewards.

\section{Discussion}
\label{sec-disc}


\noindent\textbf{Privacy effects beyond reward recipients.}
The privacy effect of public mining rewards is not limited to miners. P2Pool outputs account for only 4.65\% of all ring members but appear in 49.38\% of input rings and 55.92\% of regular transactions. In a single-input transaction, an observer can exclude a reward decoy whose public amount falls below the transaction fee, even when the true input belongs to an unrelated user. This creates a privacy externality by reducing the effective anonymity of users who have never received or spent mining rewards.


\smallskip
\noindent\textbf{Persistence of public reward information.}
Public reward information can remain useful long after a reward is created. Among referenced outputs, 62.17\% appear in at least ten rings, and the median span between their first and last cross-transaction references is 85.68 days. Output reuse thus allows public reward amounts and payout associations to remain informative months later, without further action by reward recipients. 

\smallskip
\noindent\textbf{Implications for mitigating reward leakage.}
The two leakage paths rely on different public information and thus require different mitigation strategies.
\begin{packeditemize}
    \item \textbf{Amount-based exclusion.}
    One approach is for a wallet to screen coinbase decoys and replace those whose public amounts fall below the intended transaction fee.
    This removes candidates excluded by Rule~1 without excluding all reward outputs from decoy selection.
    Such a policy must handle fee changes and be evaluated to determine whether it biases decoy selection or makes genuine reward spends easier to distinguish.
    
    \item \textbf{Cross-ring reward linkage.}
    Possible measures include using fresh addresses and avoiding consolidation of an entire recent reward batch in one transaction.
    Spending smaller batches could expose fewer same-address reward candidates, at the cost of additional transactions and fees.
    However, smaller transactions can still have full same-address coverage, so reducing batch size alone cannot eliminate linkage.
    Address rotation also cannot remove previously recorded payout associations or public reward amounts.
\end{packeditemize}

\section{Conclusion}


We empirically study how public \textit{mining reward} information affects Monero ring privacy. Reward outputs are widespread in regular transaction rings. Their public amounts enable \textit{candidate exclusion}, while payout records reveal \textit{cross-ring linkage}. These expose exploitable structure in otherwise private transactions.


\bibliographystyle{unsrt}
\bibliography{ref} 

\appendix

\section{Deferred Related Work} 
\label{sec-rw}

\noindent\textbf{Empirical characterization of Monero transactions.}
Empirical studies of Monero have shown that its public ledger still exposes substantial structure despite hiding recipients, transferred amounts, and the true spent output. M{\"o}ser et al.~\cite{moser2018empirical} provided one of the earliest large-scale measurements of Monero activity, examining transaction patterns and ring-member ages while showing that spending behavior and decoy selection produced observable statistical regularities. Mining infrastructure provides another source of structure. Wijaya et al.~\cite{wijaya2021transparency} linked public mining-pool records to on-chain transactions and showed that published payout information can expose the subsequent movement of mining-related outputs. Hammad and Victor~\cite{hammad2024monero} extended this analysis to P2Pool, documenting the growth of coinbase outputs and the effect of its payout mechanism on the output population. At the application layer, Kopyciok et al.~\cite{kopyciok2026monero} showed that transaction-level features such as input counts, fees, and timing can reveal activity associated with decentralized P2P exchanges.

These studies establish that Monero transactions are not statistically featureless. Their observable structure reflects wallet behavior, mining infrastructure, and application-specific usage. However, most prior measurements either study earlier protocol versions or focus on a specific source of activity. Modern Monero, particularly after the adoption of larger mandatory rings and the growth of P2Pool, remains less systematically characterized in terms of its transaction and ring populations.

\smallskip
\noindent\textbf{Anonymity analysis of Monero rings.}
A separate line of work asks how observable transaction structure affects the anonymity provided by Monero rings. Early studies showed that nominal ring size can substantially overstate effective anonymity. Kumar et al.~\cite{kumar2017traceability} exploited historical spending relationships, while M{\"o}ser et al.~\cite{moser2018empirical} showed that differences between true-spend and decoy age distributions could make some ring members more plausible than others. These weaknesses became less directly applicable after mandatory ring confidential
transactions (RingCT)~\cite{noether2015ringct,yuen2020ringct}, larger rings, and revisions to decoy selection.

Subsequent work moved toward joint inference over multiple rings. Yu et al.~\cite{yu2019new,yu2019rethinking} formulated traceability through transaction-graph structure and closed sets. Vijayakumaran~\cite{vijayakumaran2023analysis} later gave a polynomial-time analysis based on the Dulmage--Mendelsohn decomposition, but found limited additional traceability on newer RingCT data. Yang et al.~\cite{yang2025deanonymizing} instead weighted candidate relationships using empirical spending behavior and applied maximum weighted matching to infer likely true spends. Goodell et al.~\cite{goodell2025uniformly} take a complementary statistical perspective, showing that different transaction-generation processes can remain distinguishable even when they use the same ring mechanism. Ronge et al.~\cite{ronge2021foundations} formalized anonymity under ring sampling, while Egger et al.~\cite{egger2022defeating} analyzed partitioning samplers' resistance to graph analysis.

External information provides another way to reduce uncertainty within a ring. Wijaya et al.~\cite{wijaya2021transparency} used public mining-pool payout records to identify miner-related spending relationships, while Hammad and Victor~\cite{hammad2024monero} evaluated heuristics based on coinbase outputs, wallet bugs, and P2Pool output merging. Their results show that mining-related information remains relevant even after many early traceability heuristics have weakened. Hammad and Victor's mainnet measurements extend through October 2023 and already include the 16-member ring setting. Our study extends the observation window, distinguishes amount--fee constraints from behavioral coinbase heuristics, and evaluates reward-address and batch associations against conditional baselines. Table~\ref{tab:empirical-comparison} compares related empirical studies in detail.

\smallskip
\noindent\textbf{Other privacy threats.}
Transaction flooding can reduce effective anonymity by introducing attacker-controlled outputs into users' rings~\cite{chervinski2021flooding,rucknium2024flooding}. Cao et al.~\cite{cao2020exploring} measured Monero's P2P topology and connectivity. At the network layer, eclipse attacks isolate reachable and unreachable Monero nodes~\cite{shi2025eclipse,shi2026unreachable}, while ProxyMark links originated transactions to source IP addresses through connection manipulation and traffic watermarking~\cite{shi2026tor}. These threats involve active manipulation of the output population or network connections. Our study instead examines candidate exclusion and cross-ring reward linkage using public ledger and payout records. The findings concern on-chain anonymity and do not establish transaction-source IPs or require control over victims' peers.

\appendix

\end{document}